\pdfoutput=1
\documentclass[letterpaper,twocolumn,10pt]{article}
\usepackage{usenix2019_v3}
\usepackage{graphicx}
\usepackage{amsmath,amssymb}
\usepackage{booktabs}
\usepackage{xspace}
\usepackage{subfig}

\newcommand{\sys}{FleetRSI\xspace}
\newcommand{\phm}[1]{\vspace{.4em}\noindent\textbf{#1}\hspace{.5em}}

\begin{document}

    \date{}
    \title{
        \sys: Scaling Recursive Self-Improvement for LLM Serving via Agent-GPU Disaggregation
    }
    \author{
        {\rm Yifei Liu\textsuperscript{1}\thanks{%
        \protect\hypertarget{Hfootnote.\theHfootnote}{}%
        \protect\hypertarget{fn:equal}{}Both authors contributed equally to this work.}\hspace{.4em}%
        \thanks{\protect\hypertarget{Hfootnote.\theHfootnote}{}%
        Yifei Liu is the corresponding author (\href{mailto:liuyifei5@xiaohongshu.com}{\textcolor{black}{liuyifei5@xiaohongshu.com}}).}
        \quad Junbin Pan\textsuperscript{1}\hyperlink{fn:equal}{\footnotemark[1]}
        \quad Juntong Wu\textsuperscript{3}
        \quad Junyi Chen\textsuperscript{2}}\\
        {\rm Haiyuan Zhao\textsuperscript{1}
        \quad Xiaoxu Chen\textsuperscript{1}
        \quad Weihang Chen\textsuperscript{1}}\\
        {\textsuperscript{1}Xiaohongshu Inc.
        \quad \textsuperscript{2}Shanghai Jiao Tong University
        \quad \textsuperscript{3}Peking University}
    }
    \makeatletter
    \AddToHookNext{cmd/@maketitle/after}{%
        \global\let\fleetrsi@authornotes\@thanks
        \global\let\@thanks\@empty}
    \AddToHookNext{env/abstract/begin}{%
        \begingroup
        \renewcommand\thefootnote{\fnsymbol{footnote}}%
        \fleetrsi@authornotes
        \endgroup}
    \makeatother
    \maketitle

    \begin{abstract}
Recursive self-improvement (RSI) enables LLM agents to automatically optimize LLM serving engines across kernels, schedulers, and parallel topologies, unlocking substantial throughput and latency gains.
However, existing RSI frameworks fail to scale this optimization: serial loops advance one round at a time, statically bound parallel agents leave GPUs idle during LLM decision bubbles, and stateless accelerator pools trigger frequent engine restarts across heterogeneous serving configurations.
Consequently, tuning a single deployment stretches into multi-day cycles with severely underutilized GPUs, failing to keep pace with rapid model and workload releases.

We present \sys, the first disaggregated RSI system that separates agent exploration from GPU execution to achieve two-sided scaling across both agent concurrency and GPU capacity.
To scale orthogonal exploration without centralized dispatch bottlenecks, \sys decouples trunk-level macro planning from snapshot-pinned local optimization, steering concurrent agents along distinct directions without disruptive mid-flight resynchronization.
To overcome serial trunk verification, \sys speculatively validates queued candidates along a gain-ranked, load-adaptive prefix chain, accelerating verified, monotonic trunk evolution without stalling the GPU pool.
To prevent frequent engine restarts across mixed requests, \sys models GPU groups as stateful entities---bare GPUs or resident engines---with affinity batching, maximizing warm engine reuse as cluster capacity scales.
Evaluated on production LLM serving workloads scaling up to 128 agents and 64 GPUs, \sys sustains up to 86\% GPU pool occupancy, scales verified evaluation throughput by up to 55$\times$, and reaches target serving throughput 1.58$\times$ faster than statically bound multi-agent RSI while outperforming stock SGLang by 35.9\% within one hour.
\end{abstract}

    \section{Introduction}
\label{sec:intro}

\begin{figure}[t]
    \centering
    \includegraphics[width=\linewidth]{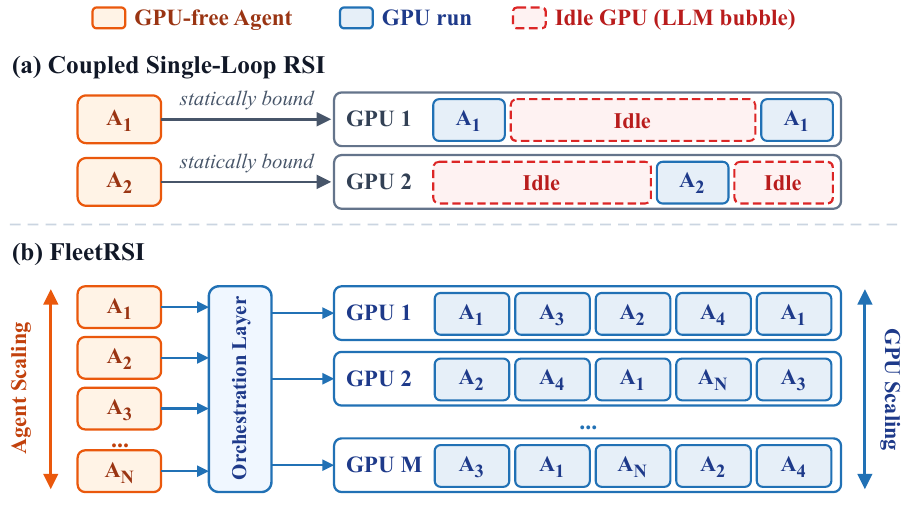}
    \caption{Coupled single-loop RSI versus \sys. (a)~Statically bound single-loop execution replicates GPU idle bubbles across agents while coupling concurrency to dedicated devices. (b)~\sys disaggregates GPU-free agents from a shared GPU pool through an orchestration layer, filling idle bubbles and enabling two-sided scaling.}
    \label{fig:intro-gap}
\end{figure}

Large language model (LLM) serving is shifting from static deployments toward rapidly evolving production fleets.
Flagship models such as GLM-5~\cite{glm5}, DeepSeek-V4~\cite{deepseekv4}, and Kimi~K3~\cite{kimik3} arrive monthly with new architectures and context regimes alongside diverse online service-level objectives (SLOs)~\cite{splitwise,distserve,mooncake}.
Engines like vLLM~\cite{vllm} and SGLang~\cite{sglang} therefore need continuous customization across parallel topologies~\cite{megascaleinfer,vidur}, request schedulers~\cite{sarathi,llumnix}, and low-level kernels~\cite{flashattention3,flashinfer}.
To automate this costly manual tuning, recursive self-improvement (RSI)~\cite{alphaevolve,adrs,openevolve,shinkaevolve,geak,evoengineer,autokernel,usmith} closes the optimization loop with LLM agents across profiling, analysis, synthesis, validation, and benchmarking, unlocking substantial throughput and latency gains.

Yet existing RSI execution models fail to scale serving optimization to production cadences.
Serial single-loop frameworks~\cite{adrs,autokernel,evoengineer} advance one candidate at a time over more than a hundred rounds, stretching tuning of a single deployment to 41.6--54.5 hours.
Naively parallelizing agents with statically bound GPUs~\cite{openevolve,shinkaevolve,alphaevolve} leaves accelerators idle during long LLM reasoning and code-synthesis stages, driving average GPU utilization down to 4.1\%.
Conversely, pooling compute as stateless bare-GPU workers~\cite{kernelevolve} suits isolated kernels but breaks down on full multi-GPU serving engines, where incompatible versions and topologies force costly cold restarts that single-engine hot-swapping~\cite{wu2026rsinfer} alone cannot avoid.

This scaling barrier stems from a lifecycle mismatch: RSI couples hour-to-day LLM decision loops with brief, bursty, and hardware-heterogeneous GPU runs.
Closing this gap requires decoupling agent exploration from GPU execution to achieve \emph{two-sided scaling}---expanding agent concurrency under a fixed GPU budget and proportionally scaling experiment throughput as GPU capacity grows (Figure~\ref{fig:intro-gap}).

We present \sys, the first disaggregated RSI system that achieves two-sided scaling for LLM serving engines---scaling autonomous optimization from single-loop, multi-day tuning to over a hundred concurrent agents sharing multi-node GPU pools.
At its core, \sys decouples long-lived, GPU-free agent exploration from brief, stateful hardware runs via fine-grained workflow splitting and declarative, short-lived testbed leases.
However, simply multiplexing concurrent agents onto a shared GPU pool cannot scale effectively on its own.
As both sides scale, distinct challenges emerge across exploration planning, candidate integration, and experiment scheduling (\S\ref{sec:bg-challenges}), which \sys addresses through three co-designed mechanisms.

\phm{C1: Decoupled trunk-level planning and snapshot-pinned optimization.}%
Without coordination, concurrent agents optimizing a shared serving trunk edit overlapping files and configurations~\cite{cooperbench}; with centralized per-worker dispatch~\cite{caid}, idle agents stall waiting for planning decisions.
\sys decouples periodic trunk-level macro planning---whose cadence is independent of agent concurrency---from local exploration pinned to a fixed trunk snapshot.
Idle agents are deterministically assigned to distinct directions without per-step central arbitration, allowing concurrent exploration to scale without dispatch bottlenecks or mid-flight resynchronization (\S\ref{sec:design-agent}).

\phm{C2: Speculative trunk integration.}%
Even as parallel exploration scales out, all locally validated edits must converge onto one evolving trunk: merging unverified patches risks conflicts or regressions~\cite{cooperbench,coagent}, whereas serial verification stalls trunk progress and idles the GPU pool.
\sys speculatively validates queued candidates in parallel along cumulative prefix chains.
Each prefix is gated on its measured gain over its immediate predecessor, and any failed link triggers cooperative cancellation of dependent suffixes, sustaining high integration throughput while preserving verified, monotonic trunk evolution (\S\ref{sec:design-integration}).

\phm{C3: Stateful resident-engine reuse and affinity batching.}%
Pooled agents submit mixed bare-GPU microbenchmarks and multi-GPU serving runs tied to distinct engine versions and topologies, so state-oblivious scheduling repeatedly interrupts hot-swapping and triggers expensive restarts.
\sys tracks each physical GPU group as either bare devices or a resident serving engine, separating cold-restart topology changes from hot-swappable edits.
A state-aware affinity scheduler batches compatible requests onto matching resident engines while preserving cross-request isolation, maximizing warm reuse and pool occupancy as GPU capacity scales (\S\ref{sec:design-gpu}).

We implement \sys across RSInfer~\cite{wu2026rsinfer} and a minimally modified hot-swappable SGLang~\cite{sglang} stack, and evaluate it on production serving workloads scaling up to 128 concurrent agents and 64 GPUs.
Across end-to-end tasks, \sys sustains up to 86\% GPU pool occupancy, scales verified evaluation throughput by up to 55$\times$, reaches target serving throughput 1.58$\times$ faster than statically bound multi-agent RSI, and outperforms stock SGLang by 35.9\% within one hour.
Ablation studies further confirm that decoupled planning, speculative integration, and state-aware affinity batching each contribute essential gains toward two-sided scaling.

    \section{Background and Motivation}
\label{sec:background}

\subsection{RSI Workflows for Inference Systems}
\label{sec:bg-rsi}

\begin{figure}[t]
    \centering
    \includegraphics[width=\columnwidth]{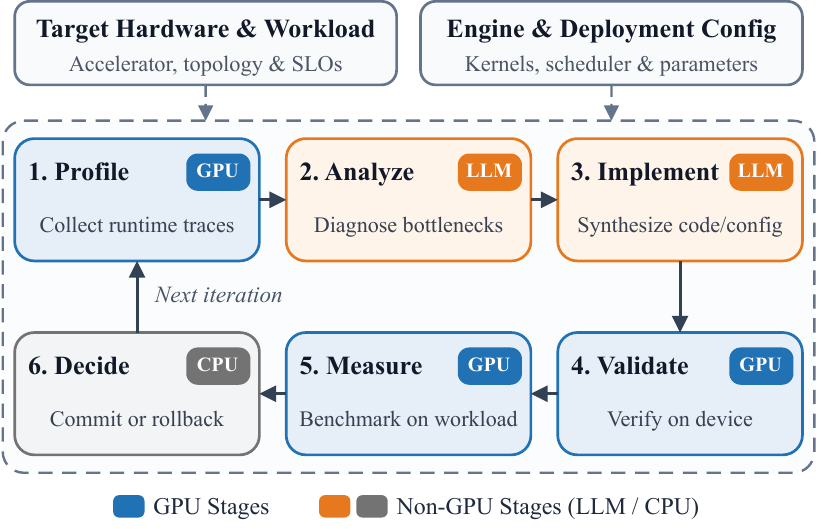}
    \caption{Six-stage RSI loop for LLM serving systems.}
    \label{fig:rsi-workflow}
\end{figure}

\begin{table*}[t]
    \centering
    \small
    \begin{tabular}{@{}llllrrrrr@{}}
        \toprule
        ID & Model               & Engine  & Hardware        & Rounds & Wall Time & Adopt Rate & Avg \texttt{measure} & Gain               \\
        \midrule
        W1 & DeepSeek-V4.1-Flash & vLLM    & 64$\times$950DT & 137    & 41.6\,h   & 22.6\%     & 883.1\,s             & +46.65\% tok/s     \\
        W2 & DeepSeek-V4.1-Flash & vLLM    & 8$\times$910C   & 293    & 54.5\,h   & 2.7\%      & 514.7\,s             & $-$17.3\% E2E lat. \\
        W3 & Qwen3-30B-A3B       & SGLang  & 8$\times$H20    & 100    & 8.9\,h    & 18.0\%     & 141.8\,s             & +101.3\% tok/s     \\
        W4 & Qwen3-30B-A3B       & RSInfer & 4$\times$H20    & 100    & 7.0\,h    & 14.0\%     & 32.8\,s              & +73.8\% tok/s      \\
        \bottomrule
    \end{tabular}
    \caption{Representative serial single-loop RSI runs across diverse LLM serving workloads.}
    \label{tab:serial-workloads}
\end{table*}

\phm{Inference systems in production.}%
Production LLM serving is not a static ``optimize-once'' target.
Engines like vLLM~\cite{vllm} and SGLang~\cite{sglang} support high-throughput, low-latency online inference, yet new model families release monthly with shifting architectures, quantization precisions, and context regimes~\cite{glm5,deepseekv4,kimik3}.
At the same time, production workloads span diverse request-length distributions, concurrency patterns, and SLOs, leaving default configurations suboptimal across traffic profiles~\cite{splitwise,distserve,mooncake}.
Sustaining efficiency requires continuous tuning across parallel topologies~\cite{megascaleinfer,vidur}, request schedulers~\cite{sarathi,llumnix}, and low-level kernels~\cite{flashattention3,flashinfer}---a manual effort with high engineering cost~\cite{vidur,adrs}.

\phm{Characteristics of RSI workflows.}%
Recent systems apply recursive self-improvement (RSI)~\cite{alphaevolve,adrs,openevolve,shinkaevolve,geak,evoengineer,kernelevolve,autokernel,wu2026rsinfer,usmith} to automate this optimization end to end.
As shown in Figure~\ref{fig:rsi-workflow}, given a target accelerator, model, and serving workload, an LLM agent repeats six stages: \texttt{profile} collects runtime traces, \texttt{analyze} diagnoses bottlenecks from historical feedback, \texttt{implement} generates source or configuration edits, \texttt{validate} checks correctness on devices, \texttt{measure} benchmarks end-to-end serving performance, and \texttt{decide} commits or rolls back the candidate.
Two workflow properties govern resource demand.
First, iterations alternate frequently between non-GPU decision stages and GPU execution stages.
Second, hardware runs span heterogeneous footprints, from bare-GPU kernel microbenchmarks to multi-GPU serving evaluations tied to distinct engine versions and parallel topologies.

\subsection{Inefficiencies of Existing RSI Execution}
\label{sec:bg-ineff}

We deployed this six-stage loop across four representative tasks W1--W4 (Table~\ref{tab:serial-workloads}), spanning 4- to 64-accelerator configurations on NVIDIA GPUs and Ascend NPUs, cold-start and hot-swappable engines, and both throughput and latency targets.
Across these tasks, RSI raises throughput by up to +101.3\% and cuts E2E latency by up to $-$17.3\%.
Even so, current execution frameworks leave optimization slow and hardware largely idle.

\begin{figure}[t]
    \centering
    \includegraphics[width=\linewidth]{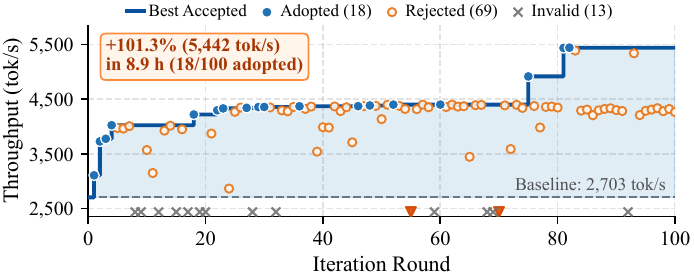}
    \caption{Stepwise throughput progression across 100 serial RSI rounds on W3.}
    \label{fig:w3-progression}
\end{figure}

\begin{figure}[t]
    \centering
    \subfloat[Serial single-loop stage breakdown.]{%
        \label{fig:moti-breakdown}%
        \includegraphics[width=\linewidth]{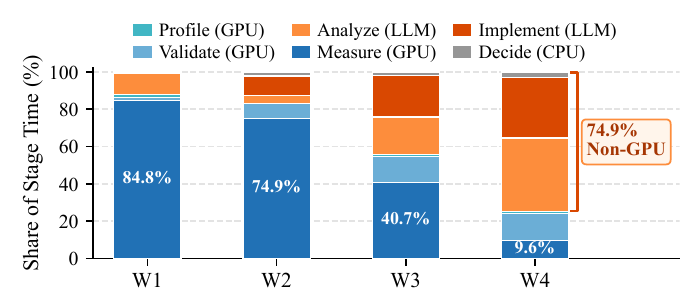}%
    }\\
    \subfloat[Allocated GPU utilization timeline on W4.]{%
        \label{fig:moti-gpu}%
        \includegraphics[width=\linewidth]{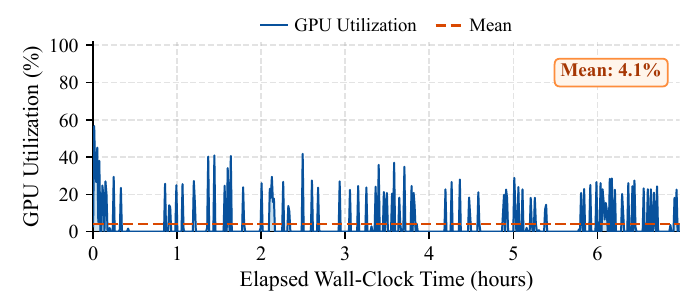}%
    }
    \caption{Empirical inefficiencies of serial single-loop RSI execution across W1--W4.}
    \label{fig:motivation}
\end{figure}

\phm{Long iteration time.}%
In serial single-loop frameworks such as AutoKernel~\cite{autokernel}, EvoEngineer~\cite{evoengineer}, and ADRS~\cite{adrs}, one agent steps through all six stages sequentially.
End-to-end serving tuning often spans over a hundred rounds: on W3 (Figure~\ref{fig:w3-progression}), throughput improves by +101.3\% across 18 adopted edits, with late gains still emerging at rounds 75 and 81 after long plateaus of rejected candidates.
As Table~\ref{tab:serial-workloads} shows, tuning a single deployment takes 41.6 hours on W1 and 54.5 hours on W2---more than two days per target configuration, well behind monthly release cadences.

Table~\ref{tab:serial-workloads} and Figure~\ref{fig:motivation}(a) reveal two reasons for this slow convergence.
First, many rounds fail validation or bring no gain and are rolled back, leaving adoption rates at 2.7\% on W2 and 14.0\%--18.0\% on W3--W4.
Second, serial non-GPU stages such as bottleneck analysis and code synthesis consume 44.1\%--74.9\% of iteration time on W3 and W4, capping how fast a single loop can run.

\phm{Low GPU utilization.}%
To speed up search, parallel frameworks such as OpenEvolve~\cite{openevolve}, ShinkaEvolve~\cite{shinkaevolve}, and AlphaEvolve~\cite{alphaevolve} run multiple agents concurrently, typically pinning exclusive GPUs to each worker (or using unscheduled process pools) to avoid interference.
Static GPU binding replicates the same idle periods across every concurrent agent.
While \texttt{measure} accounts for 40.7\%--84.8\% of wall-clock time on W1--W3 (Figure~\ref{fig:motivation}(a)), 66\%--86\% of each window goes to engine restarts, weight loading, and setup---for instance, one engine load takes 340\,s on W2, and baseline startup takes 86.0\% of the window on W3 against 4.6\,s of actual benchmarking.
Even when W4 uses RSInfer~\cite{wu2026rsinfer} hot-swapping to cut average \texttt{measure} time to 32.8\,s, allocated GPUs still sit idle for most of each round.

Figure~\ref{fig:motivation}(a)--(b) pinpoints why on W4: non-GPU LLM/CPU stages (\texttt{analyze}, \texttt{implement}, and \texttt{decide}) take 74.9\% of iteration time, average GPU utilization falls to 4.1\%, and idle devices cannot run ready work from other agents.
Static binding blocks scaling from both ends: fixed GPU budgets cannot support high agent concurrency, while adding GPUs under static binding leaves over 90\% of the added capacity idle.

\subsection{Scaling RSI: Objective and Challenges}
\label{sec:bg-challenges}

\phm{Objective.}%
Our goal is \emph{two-sided scaling}: decoupling hour- to day-long LLM agent exploration from brief, bursty GPU runs so concurrent agents dynamically share a pooled GPU cluster.
On the \emph{agent scaling} side, adding agents under a fixed GPU budget fills non-hardware decision bubbles and shortens time-to-target performance.
On the \emph{GPU scaling} side, once concurrent agents saturate the GPU pool, adding GPUs proportionally increases experiment throughput and further compresses optimization time.
Simply connecting concurrent agents to a shared GPU pool, however, encounters three challenges across exploration planning, candidate integration, and experiment scheduling.

\phm{Challenge \#1: Coordination and resynchronization impede concurrent exploration.}%
Dozens or hundreds of concurrent agents optimizing a shared \emph{serving trunk}---both engine source code and deployment configuration---face a tension between exploration orthogonality and control-plane scalability.
Uncoordinated workers edit overlapping regions~\cite{cooperbench}, centralized per-worker dispatch~\cite{caid} bottlenecks as concurrency grows, and frequent resynchronization with an advancing trunk disrupts ongoing searches.
Scaling concurrent exploration requires keeping searches orthogonal without per-step central dispatch or mid-flight interruption.

\phm{Challenge \#2: Serial trunk verification bottlenecks fast candidate integration.}%
Even as agents and GPUs scale out on both sides, validated edits from parallel branches must merge onto a single evolving trunk.
Applying unverified patches invites conflicts or regressions~\cite{cooperbench,coagent}, whereas serial verification creates a central queue that stalls trunk updates and idles the GPU cluster.
Trunk integration must keep pace with concurrent workers while preserving verified, monotonic progress.

\phm{Challenge \#3: Stateful engine restarts erode pooled GPU utilization.}%
On a shared GPU pool, asynchronous agents submit mixed leases spanning bare-GPU microbenchmarks and multi-GPU serving runs pinned to different engine versions and parallel topologies.
Reassigning devices through stateless FaaS pools~\cite{kernelevolve}, fresh containers, or naive FCFS scheduling---even on top of hot-swappable engines~\cite{wu2026rsinfer}---triggers frequent engine teardowns and cold restarts as the cluster grows.
Scheduling must maximize warm engine reuse across mixed leases while keeping measurements isolated.

    \section{\sys Design}
\label{sec:design}

\subsection{System Overview}
\label{sec:overview}

\begin{figure}[t]
    \centering
    \includegraphics[width=\columnwidth]{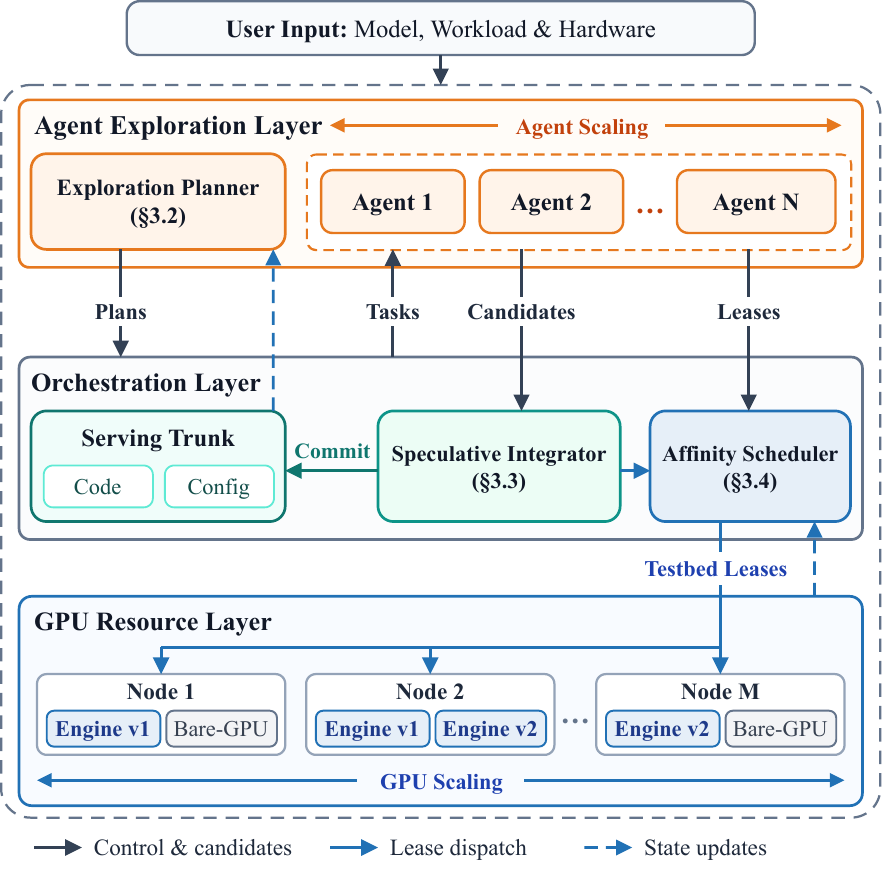}
    \caption{\sys system architecture.}
    \label{fig:arch}
\end{figure}

\phm{System architecture.}%
To achieve two-sided scaling (\S\ref{sec:bg-challenges}) and overcome the three challenges above, we design \sys, a disaggregated RSI system that scales LLM serving self-improvement across both agent concurrency and GPU capacity.
As shown in Figure~\ref{fig:arch}, \sys separates optimization into three layers:
(1)~the \emph{Agent Exploration Layer} runs in GPU-free environments and handles macro-level planning alongside concurrent code and configuration search;
(2)~the \emph{Orchestration Layer} serves as the control plane bridging the upper and lower layers, coordinating worker tasks and trunk advancement above while scheduling concurrent hardware leases below;
and~(3)~the \emph{GPU Resource Layer} manages physical accelerators across multiple nodes and provides mutually exclusive, reusable execution environments for mixed experiment workloads.

\phm{End-to-end workflow.}%
Given a target model, serving workload with SLO constraints, and target hardware, \sys initializes a serving \emph{trunk} from the baseline codebase and deployment configuration.
Figure~\ref{fig:arch} traces a candidate through these layers: a worker agent in the Agent Exploration Layer pins a snapshot of the trunk and edits it in a private worktree (\S\ref{sec:design-agent}); when testing an edit, it issues a short-lived declarative lease request to the Orchestration Layer, which dynamically dispatches the run to a suitable device group in the GPU Resource Layer (\S\ref{sec:design-gpu}).
Once the controlled hardware run finishes, the GPU Resource Layer immediately reclaims the physical devices and returns them to the shared pool.
Candidates that improve their local snapshot enter the trunk merge queue, where the orchestrator verifies that each change still improves the revision users would actually receive before publishing it to the trunk (\S\ref{sec:design-integration}).
This loop repeats until target performance or resource budgets are reached, delivering hardware-verified serving code and deployment configurations.

\phm{Lease only the hardware-dependent work.}%
Static GPU binding keeps physical accelerators occupied through non-hardware decision stages that consume 44.1\%--74.9\% of iteration time across W3--W4 (\S\ref{sec:bg-ineff}).
\sys applies \emph{fine-grained workflow splitting} by resource dependency so an agent retains its worktree throughout a search while releasing its test devices between measurements.
The \texttt{analyze}, \texttt{implement}, and \texttt{decide} stages execute entirely off the target GPUs.
Even within \texttt{profile}, \texttt{validate}, and \texttt{measure}, \sys strips CPU-only steps such as workspace preparation and offline compilation outside GPU acquisition, issuing asynchronous lease requests only for hardware-dependent runs and releasing accelerators immediately upon completion.
Concurrent asynchronous agents thus multiplex the shared GPU pool much like processes time-sharing CPU cores, eliminating non-hardware decision bubbles.

\phm{Declarative testbed lease.}%
Because serving RSI mixes bare-GPU microbenchmarks with multi-GPU serving evaluations (\S\ref{sec:bg-rsi}), pinning agents to fixed physical devices or exclusive containers breaks pool sharing and complicates topology changes.
\sys exposes a declarative, short-lived testbed lease interface between agents and physical hardware (Figure~\ref{fig:lease}).
Each worker specifies only device-agnostic logical requirements---execution mode, GPU count and topology constraints, engine commit and launch configuration, and target workload---while bare-GPU kernel microbenchmarks omit the engine specification altogether.
The Orchestration Layer handles priority scheduling and lease liveness, while the GPU Resource Layer transparently manages physical device placement, port allocation, environment preparation, and immediate reclamation upon completion or timeout.
Releasing a lease ends the worker's exclusive access, while compatible engine state---including loaded model weights---can remain resident on the devices for subsequent leases.

\begin{figure}[t]
    \centering
    \scriptsize
    \begin{tabular}{@{}l@{\hspace{0.7em}}l@{}}
        \toprule
        \multicolumn{2}{@{}l@{}}{\textbf{\# 1. Lease Request (Agent Exploration $\rightarrow$ Orchestration Layer)}} \\
        \texttt{stage: measure}                    & \textit{\# validate | measure | profile} \\
        \texttt{priority: exploration}             & \textit{\# integration > exploration} \\
        \texttt{mode: engine}                      & \textit{\# engine | bare\_gpu} \\
        \texttt{gpu\_count: 4}                     & \\
        \texttt{topology: single\_node}            & \textit{\# single\_node | multi\_node} \\
        \texttt{engine:}                           & \textit{\# omitted in bare\_gpu mode} \\
        \hspace{1em}\texttt{commit: "a3f91c2"}     & \textit{\# candidate code commit} \\
        \hspace{1em}\texttt{launch\_cfg: \{tp: 4, ...\}} & \textit{\# launch args \& env} \\
        \texttt{workload: "bench\_slo\_w3"}        & \textit{\# benchmark / unit-test payload} \\
        \texttt{timeout: 300s}                     & \textit{\# hard execution cap} \\
        \midrule
        \multicolumn{2}{@{}l@{}}{\textbf{\# 2. Granted Lease (Orchestration $\leftrightarrow$ GPU Resource Layer)}} \\
        \texttt{lease\_id: "L-10482"}              & \textit{\# lease handle for heartbeat \& release} \\
        \texttt{allocations:}                      & \textit{\# supports single- or multi-node} \\
        \hspace{1em}\texttt{- node: "node-03"}     & \\
        \hspace{2em}\texttt{gpu\_uuids: [GPU-0..3]} & \\
        \hspace{2em}\texttt{ports: [31000, 31001]} & \\
        \texttt{heartbeat\_ttl: 30s}               & \textit{\# liveness lease; reclaimed on exit/timeout} \\
        \bottomrule
    \end{tabular}
    \caption{Declarative testbed lease interface separating device-agnostic agent requests from physical resource binding.}
    \label{fig:lease}
\end{figure}

\subsection{Decoupled Trunk-Level Planning and Parallel Optimization}
\label{sec:design-agent}

\begin{figure}[t]
    \centering
    \includegraphics[width=\columnwidth]{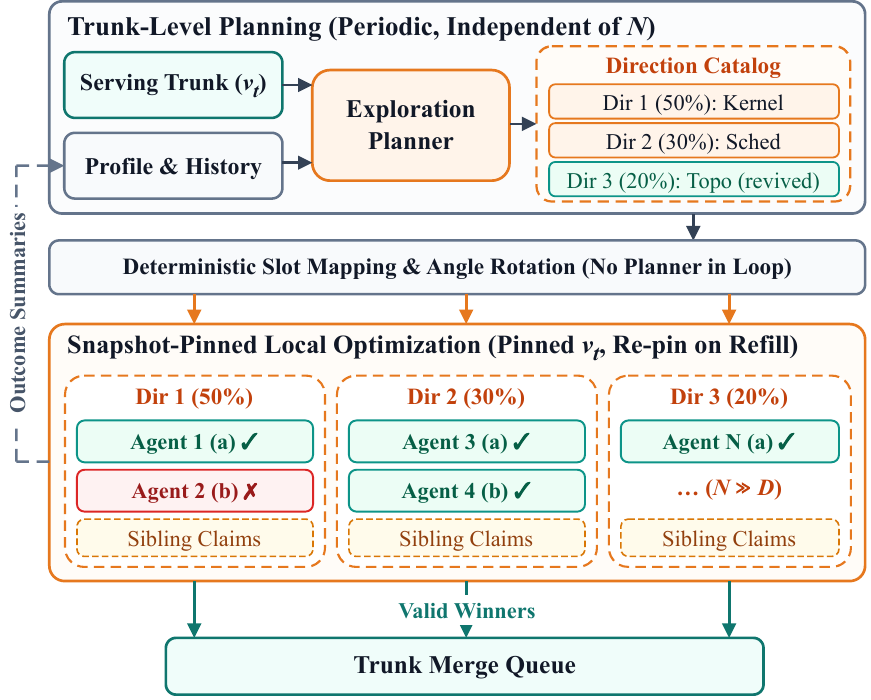}
    \caption{Decoupled trunk-level planning and snapshot-pinned parallel optimization.}
    \label{fig:planning}
\end{figure}

Scaling concurrent exploration over a shared serving trunk requires balancing exploration orthogonality with control-plane scalability.
Two natural strawmen highlight this tension:
\textbf{uncoordinated parallel exploration} lets independent workers read the trunk and edit freely, but without direction partitioning they spend budgets editing overlapping files and configurations~\cite{cooperbench};
conversely, \textbf{centralized master dispatch} uses a central agent to track every worker's history and assign tasks explicitly~\cite{caid}, preserving orthogonality at the cost of a serialized control plane.
In our centralized prototype, a single planning assignment takes 3--4\,min, preventing scale-out to dozens or hundreds of concurrent agents.

The key insight of \sys is that macro-level exploration planning depends only on the current state of the serving trunk and aggregated per-direction outcome summaries, without tracking individual workers.
\sys therefore separates two decisions that recur at different rates: which macro directions the current bottleneck makes promising, and which idle worker should explore each direction (Figure~\ref{fig:planning}).

\phm{Plan once per trunk update interval.}%
Whenever the serving trunk accumulates a configured number of commits or an elapsed time window passes, the exploration planner runs a single macro-planning pass at a cadence independent of agent concurrency.
Using the refreshed trunk \texttt{profile}, the system knowledge base, and structured outcome summaries grouped by direction, it emits an orthogonal catalog of macro directions, relative weights, and candidate exploration perspectives.
When trunk evolution shifts runtime bottlenecks---for example, a kernel speedup exposing a request-scheduling bottleneck---the planner can cite prior summaries to shift weights or reopen directions previously discarded for low gain or conflicts, avoiding permanently missing latent speedups.

Between planning passes, the Orchestration Layer deterministically maps idle agent slots to orthogonal directions in proportion to the latest weights and rotates intra-direction perspectives upon each reassignment.
Concurrent workers pursuing the same direction also consult lightweight sibling-claim summaries listing the files and configuration keys their peers have claimed, steering clear of overlapping edits.
Slot assignment thus takes effect immediately without runtime planner interaction.

\phm{Keep the baseline stable during a local round.}%
To sustain concurrent iteration without centralized coordination, \sys pins both the current trunk codebase and its deployment configuration as a local baseline in each worker's isolated worktree, ensuring that upstream trunk commits cannot shift the baseline halfway through an evaluation.
Each worker generates and tests candidates against its pinned baseline for accuracy, quality, and net performance gain, discarding failed attempts while recording structured failure summaries for future planning.

Because a pinned baseline gradually drifts as other workers publish improvements, \sys bounds the number of local rounds per task and refreshes each worker's snapshot between rounds or upon reassignment.
Locally validated winners proceed without disrupting other in-flight branches and enter the shared trunk merge queue managed by the Orchestration Layer, which resolves remaining version drift during hardware re-verification (\S\ref{sec:design-integration}).

\subsection{Speculative Trunk Integration}
\label{sec:design-integration}

\begin{figure}[t]
    \centering
    \includegraphics[width=\columnwidth]{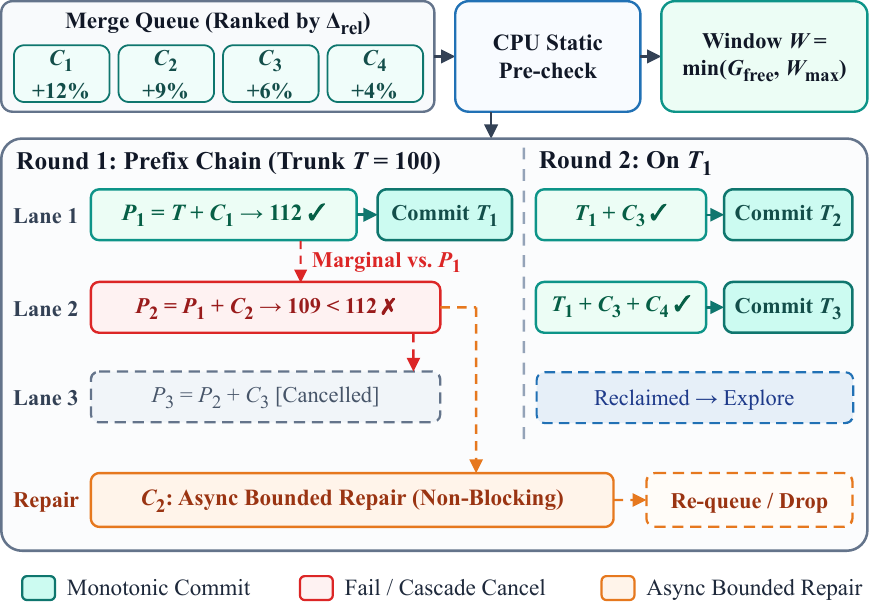}
    \caption{Speculative trunk integration with prefix-chain validation, predecessor-gated publication, and non-blocking bounded repair.}
    \label{fig:speculative}
\end{figure}

Every queued candidate has improved its pinned local snapshot, and the integrator must verify whether it still improves the serving trunk after earlier candidates have landed.
A conventional \textbf{serial FIFO merge queue} validates only the head candidate at a time, turning trunk integration into a centralized bottleneck that limits scaling on both sides.
In our serial FIFO baseline, verification queueing delays reach 44\,min at the median (up to 50\,min), stalling trunk evolution and idling the shared GPU pool whenever concurrent agents await an updated baseline or replanning cycle.

The key insight of \sys is that optimizations passing local accuracy, quality, and gain gates on a slightly older snapshot remain effective on the latest trunk with high probability.
\sys exploits this property via \emph{speculative trunk integration}, decoupling parallel hardware validation from ordered trunk publication (Figure~\ref{fig:speculative}).

\phm{Construct and test candidate prefixes.}%
Before requesting GPUs, the Orchestration Layer pre-checks the merge queue on CPUs for three-way code patch conflicts, semantic configuration-key clashes, and empty no-op deltas, pruning static conflicts early without wasting GPU time.
If two candidates are individually applicable to the trunk but mutually exclusive, the orchestrator forks parallel branches directly on the current trunk $T$ and selects the winner by measured performance, preventing mutually exclusive edits from blocking the queue.
For non-conflicting leading candidates $C_1,\ldots,C_W$, the orchestrator speculates that predecessors will pass, constructs cumulative prefix chains $P_0=T$ and $P_k=P_{k-1}+C_k$, and dispatches them concurrently across isolated leased GPU groups while earlier prefixes are still under test.

\phm{Publish against the immediate predecessor.}%
Figure~\ref{fig:speculative} illustrates why gating against the right baseline is essential to prevent regressions from riding on earlier gains.
Starting from an initial trunk score of 100, the first prefix scores 112 and the second scores 109: although $P_2$ beats the original trunk of 100, committing it would undo part of $P_1$'s improvement.
Each prefix $P_k$ is therefore measured in parallel but gated strictly against the measured performance of its immediate predecessor $P_{k-1}$.
The orchestrator publishes $P_k$ atomically as the new trunk in order only after $P_{k-1}$ has committed and $P_k$ passes all correctness and performance gates---requiring an increase for throughput objectives and a reduction for latency objectives.
When the marginal difference falls within a narrow measurement noise band, the integrator switches the same leased GPU group back to $P_{k-1}$ in place for paired verification, eliminating cross-machine variance.

\phm{Cancel dependent tests and preserve eligible candidates.}%
In the example above, rejecting $C_2$ invalidates the downstream speculative run of $T+C_1+C_2+C_3$.
Once a prefix link fails, the integrator sends a cooperative cancellation signal to abort stale downstream runs, reclaims their devices after clean teardown, and re-stages remaining eligible candidates such as $C_3$ on the updated trunk $T+C_1$.
For conflicting edits or regressions that still pass correctness, the integrator releases the trunk write lock and launches asynchronous bounded repair, restricting edits to the files and configuration keys touched by the original candidate under a retry cap.
Candidates exhausting retries are dropped, while unaffected queued candidates continue advancing during repair.

\phm{Choose the order and width of speculation.}%
Because failed speculation wastes downstream runs, \sys bounds speculative overhead through ordering and window control.
First, the orchestrator ranks queued candidates in descending order of normalized local gain over their own pinned baseline---for throughput, $\Delta_{\mathrm{rel}}=(M_{\mathrm{local}}-M_{\mathrm{base}})/M_{\mathrm{base}}$, with reductions counted positively for latency.
High-gain candidates are comparable across snapshots and resilient to measurement noise or trunk drift, reducing cascade cancellations while realizing larger speedups early; publication still depends on measured gain against the preceding prefix.

Second, a wider speculation window overlaps more tests but puts more GPU time at risk if an early prefix fails.
Tracking idle cluster GPUs $G_{\mathrm{free}}$, the orchestrator bounds the prefix window by $W=\max(1,\min(G_{\mathrm{free}},W_{\max}))$: expanding wide prefix chains when GPUs are plentiful to drain the queue and avoid cluster idling, and shrinking toward serial validation under heavy exploration load.
Actual concurrency also depends on the leases that can be placed---eight idle GPUs can host at most two four-GPU tests, and fewer when free devices do not satisfy topology constraints---while a window of one retains the queue head for the next suitable allocation.

\subsection{Resident Engine Reuse and Affinity Batching}
\label{sec:design-gpu}

\begin{figure}[t]
    \centering
    \includegraphics[width=\columnwidth]{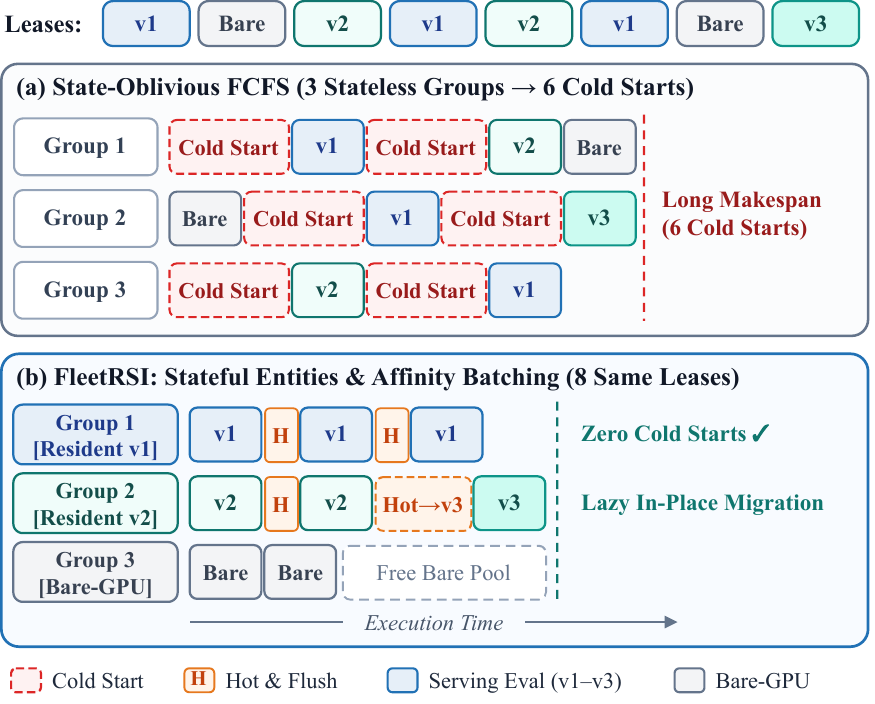}
    \caption{State-oblivious FCFS versus \sys state-aware resident engine reuse and affinity batching.}
    \label{fig:affinity}
\end{figure}

As shown in \S\ref{sec:bg-ineff}, stateless isolation schemes such as FaaS~\cite{kernelevolve} or per-experiment containers tear down and rebuild serving engines on every switch, spending 66\%--86\% of each measurement window on cold starts in W1--W3.
While \sys builds on RSInfer's hot-update mechanism~\cite{wu2026rsinfer} so a GPU group holding loaded weights can test compatible edits in place, engine-level hot-swapping alone cannot eliminate switching overhead under pooled multi-agent exploration.
Because concurrent leases mix bare-GPU microbenchmarks with multi-GPU serving runs tied to distinct engine versions and parallel topologies, stateless cold-start scheduling over FCFS slots repeatedly evicts resident engines and leaves restarts at 38.5\% of median evaluation time even on a 27B model.

The key insight of \sys is that the cost of a lease depends on what the preceding lease left on its devices: jointly modeling physical GPU groups as stateful execution entities---either bare devices or resident serving engines---enables state-aware matching and affinity batching across compatible requests (Figure~\ref{fig:affinity}).

\phm{Match a request to a resident deployment.}%
The GPU Resource Layer manages each physical GPU group as a stateful execution entity: either bare devices or a resident hot-swappable engine pinned to an active deployment fingerprint covering its code baseline, launch configuration, and loaded weight state.
Based on this state view, \sys distinguishes two compatibility boundaries.
Engine source edits and mutable runtime configurations passing a lightweight compatibility pre-check fall within the hot-swappable boundary and update in place while preserving GPU-resident weights.
Structural changes to GPU count, parallel topology, or process-start environment variables cross the cold-restart boundary and require engine teardown and rebuild.
The scheduler uses this distinction whenever multiple idle groups satisfy the same hardware footprint.

\phm{Batch compatible requests and migrate on demand.}%
Within a bounded lookahead window at the head of the queue, the Orchestration Layer classifies pending leases by execution mode and deployment fingerprint, applying \emph{state-aware affinity batching} to route compatible serving tests consecutively onto matching idle resident engines for zero-restart reuse while steering bare-GPU work onto available bare groups.
Resident engines evolve via \emph{lazy migration}: publishing a new trunk revision does not trigger fleet-wide restarts; instead, each resident group migrates in place within the hot-swappable boundary when an arriving lease requests the compatible revision, and is torn down only when crossing a cold boundary or when overlapping devices are claimed by an incompatible topology or bare-GPU lease.

In addition, trunk validation (\S\ref{sec:design-integration}) reserves the highest queueing priority because publishing a verified revision establishes the baseline for subsequent exploration.
A waiting integration test acquires the next suitable idle allocation ahead of ordinary exploration requests, while any measurement already running keeps exclusive access through completion.

\phm{Retain weights and reset measurement state.}%
Keeping model weights resident across leases is useful only if one experiment cannot perturb the next experiment's baseline.
To preserve measurement fidelity, the GPU Resource Layer enforces exclusive GPU-group and port ownership during each lease, drains request queues and flushes prefix caches before measurement, and audits post-run state transitions while rolling the engine back to a clean baseline afterward.
At both lease boundaries, it verifies exclusive compute-process occupancy and engine health, quarantining only faulty GPU groups upon unexpected failures or ownership ambiguity so localized errors cannot corrupt subsequent measurements or stall the rest of the pool.

This isolation policy targets multi-agent concurrency within a single-user controlled cluster, deliberately trading per-experiment container or VM isolation for lightweight lease-level isolation to eliminate cold restarts.
It assumes agents may produce buggy or crashing edits without acting maliciously; untrusted multi-tenant deployments can layer stronger container or VM isolation at a corresponding cost to warm-state reuse.

    \section{Implementation}
\label{sec:implementation}

We implement \sys in approximately 39K lines of Python across 57 modules, targeting hot-swappable LLM serving engines---RSInfer~\cite{wu2026rsinfer} natively and SGLang~\cite{sglang} with minimal hot-swap modifications---across multi-node GPU clusters.
Coding agents assisted in implementing and testing components of \sys under human review, while the system architecture, core mechanisms, and experimental evaluations are designed and verified by the authors.

\phm{Low-contention orchestration and lease recovery.}%
The Orchestration Layer persists trunk revisions, the merge queue, and exclusive GPU-UUID and port ownership in a local SQLite database configured in WAL mode.
To avoid write-lock contention under high agent concurrency, a dedicated dispatch thread handles lease assignment, checks SQLite \texttt{data\_version} optimistically to skip redundant reads, and batches worker lease heartbeats periodically.
Each granted allocation carries a unique \texttt{lease\_token} and expiration timestamp that fence completion, release, and recovery against stale workers; expired leases retain their device reservations until verified cleanup completes before returning the GPUs to the pool.

\phm{Multi-node execution and workspace isolation.}%
For multi-node serving allocations, the GPU Resource Layer coordinates rank-level hot updates and rollbacks atomically across hosts, invoking the engine control plane's dry-run pre-check to verify process liveness before commit and falling back to a cold restart on violation.
To prevent concurrent agents from corrupting shared build state or drifting across evaluations, \sys caches immutable dependency artifacts read-only while isolating per-candidate JIT compilation workspaces, and evaluates every serving candidate against frozen deterministic token inputs and a golden reference.

\phm{Single-flight configuration deduplication.}%
To eliminate redundant hardware runs for configuration-only edits, \sys canonicalizes launch-argument aliases and environment variables, computes a SHA-256 digest over the normalized config, baseline commit, and benchmark specification, and enforces single-flight deduplication via a SQLite unique key before acquiring GPUs.

    \section{Evaluation}
\label{sec:evaluation}

\begin{figure*}[!t]
    \centering
    \includegraphics[width=0.98\textwidth]{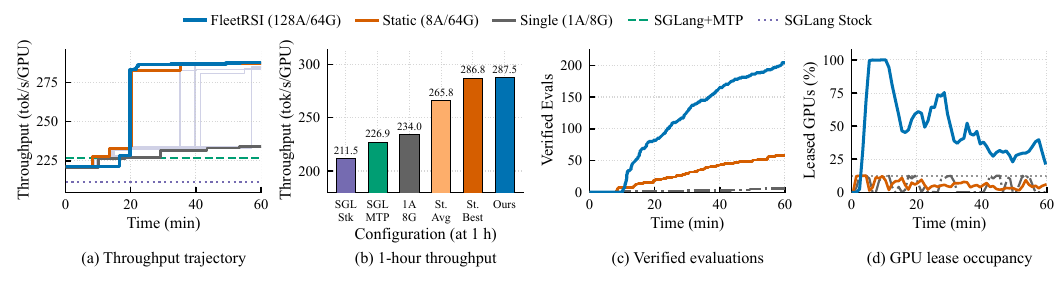}
    \caption{One-hour end-to-end comparison on 64 GPUs (RQ1): (a)~verified trunk serving throughput against static multi-agent workers, single-agent execution, and official SGLang baselines; (b)~final serving throughput at one hour; (c)~cumulative verified evaluations completed; (d)~cluster-wide active GPU lease occupancy.}
    \label{fig:eval-e2e}
    \vspace{-1ex}
\end{figure*}

We evaluate \sys through five questions about how quickly it delivers a verified trunk improvement, how that time changes with agent and GPU counts, and what roles planning, integration, and scheduling play:
\begin{list}{\textbf{RQ\arabic{enumi}.}}{%
    \usecounter{enumi}%
    \settowidth{\labelwidth}{\textbf{RQ5.}}%
    \setlength{\labelsep}{0.5em}%
    \setlength{\leftmargin}{\labelwidth}%
    \addtolength{\leftmargin}{\labelsep}%
    \setlength{\itemsep}{1pt}%
    \setlength{\parsep}{0pt}%
    \setlength{\topsep}{4pt}%
}
    \item Under a fixed GPU budget, how quickly does the published trunk reach a target serving throughput?
    \item How does experiment throughput scale as we add agents to a fixed GPU pool and then grow both resources together?
    \item How does trunk-level planning affect worker concurrency, pool occupancy, and evaluation throughput?
    \item How much integration throughput and cluster utilization does speculative validation preserve, and what GPU overhead do failed speculations add?
    \item How much engine-switching overhead and memory churn does resident engine reuse eliminate on operator-optimization leases?
\end{list}

\subsection{Experiment Setup}
\label{sec:eval-setup}

\phm{Testbed.}%
All experiments run on an eight-node cluster, each housing eight 96\,GB NVIDIA H20 GPUs for 64 GPUs in total.
Unless noted otherwise, runs execute on RSInfer~\cite{wu2026rsinfer} under a single coordinator managing SQLite lease state and per-node health telemetry.

\phm{Model and workload.}%
Each configuration optimizes BF16 Qwen3.8-27B, carrying 51.75\,GiB weights, from an identical Stage-0 baseline of 221.5\,tok/s/GPU.
Our formal serving benchmark issues 64 concurrent requests of 1,536 input and 192 output tokens under a deterministic seed.
Before admission, every candidate must clear a $4\times 48$-request exact greedy token-ID and text Golden gate with zero runtime errors.

\phm{Baselines and ablations.}%
We evaluate \sys against two deployment baselines and three per-pillar ablations, all seeded identically:
\textbf{Static Multi-Agent (8A/64G)} pins eight independent single-loop agents statically to dedicated eight-GPU nodes,
\textbf{Single-Agent Native (1A/8G)} runs one serial loop on a single node,
and official \textbf{SGLang v0.5.17}~\cite{sglang} provides external stock and MTP baselines on the same hardware at 211.5 and 226.9\,tok/s/GPU.
To isolate individual pillars, we toggle one mechanism at a time against \sys: \textbf{Centralized Dispatch} plans per worker serially instead of issuing trunk-level macro waves; \textbf{Serial FIFO Integration} disables speculation with $W_{\max}=1$; and \textbf{Cold-Start + FIFO} tears down and restarts engines on every lease without resident state tracking.

\subsection{End-to-End Performance}
\label{sec:eval-e2e}

\phm{Throughput trajectory and convergence.}%
Running 128 agents across 64 GPUs, \sys pushes verified trunk throughput to 287.5\,tok/s/GPU within one hour (Figure~\ref{fig:eval-e2e}(a)--(b)).
That gain improves serving speed by 29.8\% over the Stage-0 start, 35.9\% over stock SGLang, and 26.7\% over SGLang with MTP.
Measured to a common 285\,tok/s/GPU target, \sys converges in 22.3\,min compared with 35.2\,min for the fastest Static Multi-Agent worker, saving 12.9\,min for a 1.58$\times$ wall-clock speedup.
Static isolation also leaves wide cross-node variance: although the best worker reaches 286.8\,tok/s/GPU, three nodes stall at or below 234.3\,tok/s/GPU and node~\texttt{w0} fails at 37.9\,min, dragging the eight-node mean down to 265.8\,tok/s/GPU.
Single-Agent Native trails far behind at 234.0\,tok/s/GPU after one hour---reaching at 53.3\,min what \sys passes in 19.8\,min, a 2.69$\times$ lag---and plateaus at 234.5\,tok/s/GPU even at 123.7\,min.

\phm{Evaluation throughput and GPU lease occupancy.}%
Faster convergence comes directly from turning idle nodes into active exploration capacity.
Within the same hour, \sys completes 204 verified evaluations, delivering 3.5$\times$ the 58 combined evaluations across all eight static nodes and 34.0$\times$ the 6 evaluations from Single-Agent Native (Figure~\ref{fig:eval-e2e}(c)).
Over that hour, \sys sustains a 49.0\% mean active GPU lease occupancy and reaches 100\% during parallel waves, compared with 5.8\% for Static Multi-Agent and 5.4\% for Single-Agent Native---8.4$\times$ and 9.0$\times$ higher utilization (Figure~\ref{fig:eval-e2e}(d)).
That gap is structural: each static worker exercises at most one GPU at a time on a dedicated eight-GPU node while seven peer GPUs sit idle and the lone card stalls behind LLM synthesis, capping hardware utilization below 12.5\% until fine-grained sharing removes the boundary.

\subsection{Two-Sided Scaling}
\label{sec:eval-scaling}

\begin{figure}[t]
    \centering
    \includegraphics[width=\linewidth]{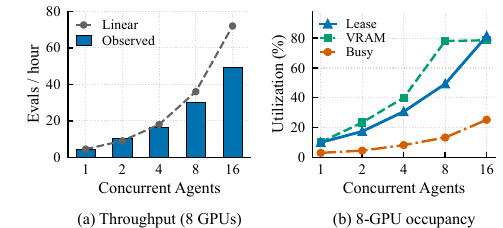}
    \caption{Agent scaling on fixed 8 GPUs over 40\,minutes (RQ2): (a)~verified evaluation throughput against ideal linear scaling; (b)~steady lease, VRAM, and GPU busy utilization.}
    \label{fig:eval-scaling-agent}
    \vspace{-1ex}
\end{figure}

\begin{figure}[t]
    \centering
    \includegraphics[width=\linewidth]{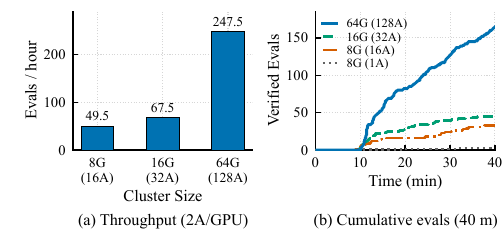}
    \caption{Joint cluster scaling at 2 agents/GPU over 40\,minutes (RQ2): (a)~verified evaluation throughput from 8 to 64 GPUs; (b)~cumulative verified evaluations over 40\,minutes versus the 1A/8G baseline.}
    \label{fig:eval-scaling-joint}
    \vspace{-1ex}
\end{figure}

\begin{figure}[t]
    \centering
    \includegraphics[width=\linewidth]{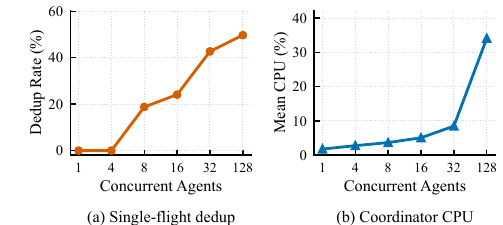}
    \caption{Control-plane scaling overhead across 1--128 concurrent agents (RQ2): (a)~SHA-256 single-flight configuration deduplication rate prior to GPU acquisition; (b)~mean single-coordinator CPU utilization.}
    \label{fig:eval-scaling-overhead}
    \vspace{-1ex}
\end{figure}

We next measure how \sys scales over aligned 40-minute windows, adding agent concurrency on a single node before expanding GPUs and agents in tandem.

\phm{Agent scaling on fixed GPUs.}%
Sweeping concurrent agents from 1 to 16 on eight GPUs lifts verified throughput smoothly from 4.5 to 30.0\,evals/h at 8 agents and 49.5\,evals/h at 16 agents---an 11.0$\times$ speedup without additional hardware (Figure~\ref{fig:eval-scaling-agent}(a)).
Driving that gain, steady GPU lease occupancy climbs from 10.0\% to 81.4\% and peaks at 86.1\%, while mean GPU busy rises 8.4$\times$ from 3.0\% to 25.2\% (Figure~\ref{fig:eval-scaling-agent}(b)).
Through eight agents, median GPU queue wait stays under 0.1\,s because throughput is still agent-supply bound; at 16 agents, aggregate demand saturates the eight-GPU pool and median queue wait reaches 30.0\,s.

\phm{Joint GPU and agent scaling.}%
Holding this two-agent-per-GPU saturation ratio constant as we grow the cluster from 8 to 16 and 64 GPUs lifts evaluation throughput from 49.5 to 67.5 and 247.5\,evals/h---a 5.0$\times$ gain over the single-node pool and 55.0$\times$ over 1A/8G (Figure~\ref{fig:eval-scaling-joint}(a)).
Across the 40-minute window, cumulative verified evaluations track the same progression at 33, 45, and 165 completions versus 3 for 1A/8G (Figure~\ref{fig:eval-scaling-joint}(b)).

\phm{Control-plane scaling overhead.}%
Scaling exploration raises coordination pressure only modestly.
As concurrency grows from 1 to 128 agents, SHA-256 single-flight deduplication filters redundant configuration trials before GPU acquisition---eliminating 18.8\% at 8 agents, 24.1\% at 16, 42.7\% at 32, and 49.7\% at 128 (Figure~\ref{fig:eval-scaling-overhead}(a)).
Over the same sweep, single-coordinator CPU grows from 1.8\% to a 34.1\% mean and 37.6\% peak at 128 agents with 543\,MiB RSS and zero rate-limit errors (Figure~\ref{fig:eval-scaling-overhead}(b)), while the cluster maintains 99.6\% resident weight reuse.

\subsection{Trunk-Level Planning}
\label{sec:eval-planning}

\begin{figure}[t]
    \centering
    \includegraphics[width=\linewidth]{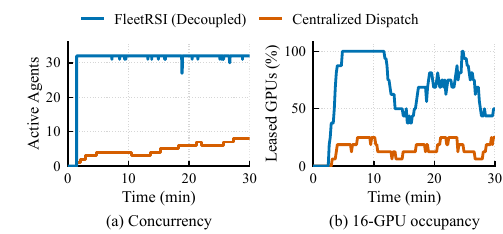}
    \caption{Trunk-level planning versus centralized dispatch on 16 GPUs and 32 agents over 30\,minutes (RQ3): (a)~active worker concurrency; (b)~16-GPU pool lease occupancy.}
    \label{fig:eval-plan-concurrency}
    \vspace{-1ex}
\end{figure}

\begin{figure}[t]
    \centering
    \includegraphics[width=\linewidth]{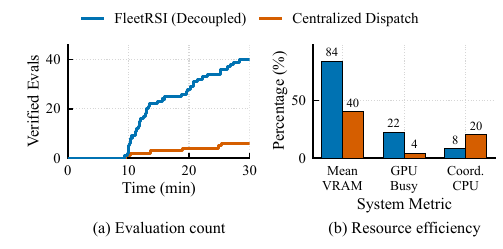}
    \caption{Throughput and system efficiency under decoupled planning versus centralized dispatch (RQ3): (a)~cumulative verified evaluations; (b)~mean VRAM residency, hardware GPU busy utilization, and coordinator CPU.}
    \label{fig:eval-plan-efficiency}
    \vspace{-1ex}
\end{figure}

To isolate trunk-level macro planning, we run 32 agents across 16 GPUs for 30\,minutes against Centralized Dispatch.
Decoupled waves ramp 90\% of workers within 87.7\,s and hold 32.0 active workers in steady state, whereas Centralized Dispatch serializes agents behind 31.5--265.8\,s per-worker planning calls and strands steady concurrency 5.5$\times$ lower at 5.9 workers (Figure~\ref{fig:eval-plan-concurrency}(a)).

With fewer active workers submitting leases, Centralized Dispatch drops mean GPU occupancy 4.6$\times$ from 67.5\% to 14.7\% (Figure~\ref{fig:eval-plan-concurrency}(b)).
\sys therefore completes 40 verified evaluations in 30\,minutes versus 6 under Centralized Dispatch---80 versus 12\,evals/h, a 6.7$\times$ throughput advantage (Figure~\ref{fig:eval-plan-efficiency}(a)).
Macro planning also doubles mean VRAM residency from 40.4\% to 83.7\%, raises steady hardware GPU busy 5.2$\times$ from 4.3\% to 22.4\%, and cuts coordinator CPU 2.5$\times$ from 20.2\% to 8.0\% (Figure~\ref{fig:eval-plan-efficiency}(b)).

\subsection{Speculative Integration}
\label{sec:eval-integration}

\begin{figure}[t]
    \centering
    \includegraphics[width=\linewidth]{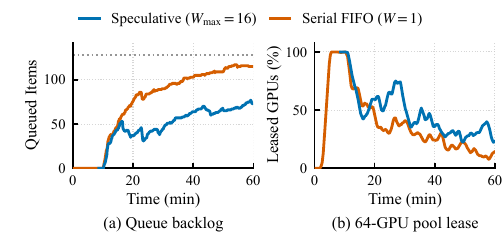}
    \caption{Speculative integration ($W_{\max}=16$) versus serial FIFO ($W=1$) on 64 GPUs and 128 agents over one hour (RQ4): (a)~queued integration backlog; (b)~active 64-GPU lease occupancy.}
    \label{fig:eval-integ-queue}
\end{figure}

\begin{figure}[t]
    \centering
    \includegraphics[width=\linewidth]{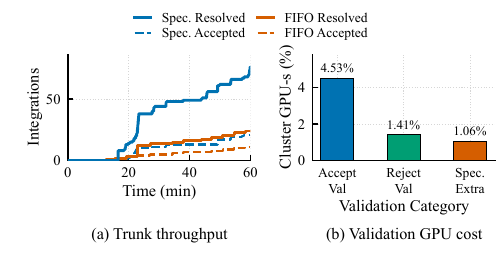}
    \caption{Integration throughput and GPU overhead (RQ4): (a)~cumulative resolved and accepted integrations; (b)~validation GPU-seconds as a share of total cluster leased time under speculation.}
    \label{fig:eval-integ-throughput}
\end{figure}

Next, we compare speculative prefix validation---which reaches a live width of 10 under $W_{\max}=16$---against Serial FIFO over one hour with 128 agents and 64 GPUs, holding planning and resident pools fixed.
Serial FIFO simply cannot drain candidates as fast as workers generate them: the queue climbs to 117 items, averages 106.3 over 30--60\,min, and leaves 116 submissions unresolved at one hour after a 44.0\,min median wait reaching 50.0\,min at the tail (Figure~\ref{fig:eval-integ-queue}(a)).
This backlog starves new exploration waves, pulling Serial FIFO lease occupancy down to 21.2\% over 30--60\,min and 10.5\% in the final five minutes, while \sys maintains 34.6\% and 32.7\% across the same intervals (Figure~\ref{fig:eval-integ-queue}(b)).

By overlapping prefix chains, \sys resolves 76 integration candidates per hour versus 24 under Serial FIFO---a 3.2$\times$ gain---and publishes 21 versus 11 verified trunk upgrades, nearly doubling progress at 1.9$\times$ (Figure~\ref{fig:eval-integ-throughput}(a)).
Crucially, speculation stays cheap: across all 83,113 leased GPU-seconds, accepted prefix validations take 4.53\% and final rejections take 1.41\%, while cancelled speculative suffixes and retests consume just 877 GPU-seconds, or 1.06\% of cluster time (Figure~\ref{fig:eval-integ-throughput}(b)).

\subsection{Affinity Batching and Resident Engine Reuse}
\label{sec:eval-affinity}

\begin{figure}[t]
    \centering
    \includegraphics[width=\linewidth]{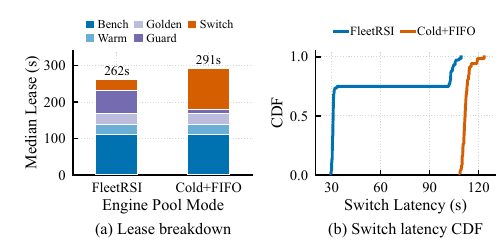}
    \caption{Engine-switching overhead on 100\% operator patches across 32 GPUs and 64 agents over 30\,minutes (RQ5): (a)~median per-lease phase breakdown; (b)~steady-state switch-latency CDF.}
    \label{fig:eval-pool-switch}
\end{figure}

\begin{figure}[t]
    \centering
    \includegraphics[width=\linewidth]{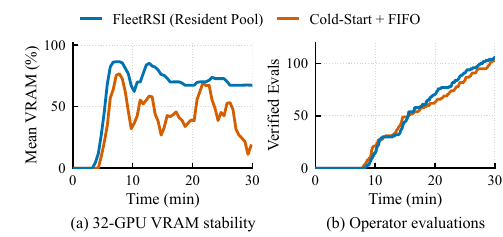}
    \caption{Memory stability and operator throughput under resident reuse versus cold-start FIFO (RQ5): (a)~mean 32-GPU VRAM occupancy; (b)~cumulative verified operator evaluations.}
    \label{fig:eval-pool-stability}
\end{figure}

Finally, we isolate stateful resident engine reuse and affinity batching from Cold-Start + FIFO across 64 agents and 32 GPUs over 30\,minutes, restricting edits to executable Triton/CUDA operator patches so every valid submission exercises kernel hot-swapping.
On warm hits, \sys slashes median engine-switching latency 3.65$\times$ from 112.1\,s down to 30.7\,s in-place apply---eliminating 81.4\,s of reload overhead out of the 107.8\,s cold engine startup and teardown path while preserving 100\% of GPU-resident weights (Figure~\ref{fig:eval-pool-switch}(a)).
Across the 12--30\,min steady window, 73.7\% of evaluations land on warm engines at a 30.9\,s median switch latency versus 111.7\,s under Cold-Start + FIFO, and even cold fallbacks stay bounded near 104\,s (Figure~\ref{fig:eval-pool-switch}(b)).

Keeping engines resident also anchors cluster VRAM at 71.8\% $\pm$ 5.1\% in steady state instead of the 43.3\% $\pm$ 13.8\% reload sawtooth under Cold-Start + FIFO, cutting memory volatility 2.7$\times$ (Figure~\ref{fig:eval-pool-stability}(a)).
Figure~\ref{fig:eval-pool-switch}(a) lays out the full lease budget: both designs spend identical time on the 64-request benchmark at 111.0\,s, kernel warmup at 27.0\,s, and prefix flush plus Golden checks at 31.7\,s, while \sys invests 61.0\,s in post-run state rollback and health guards rather than 9.7\,s of process teardown.
Even at 27B where checkpoints still fit comfortably on a single GPU, warm leases finish 29.9\,s faster at a 261.5\,s median versus 291.4\,s, completing 106 versus 103 verified operator evaluations in 30\,minutes and 253 versus 240\,evals/h in steady state (Figure~\ref{fig:eval-pool-stability}(b)) while eliminating the 38.5\% cold-restart tax that becomes prohibitive at multi-hundred-billion-parameter scale.

    \section{Related Work}
\label{sec:related-work}

\phm{Recursive self-improvement for systems and kernels.}%
Evolutionary and agentic search frameworks such as AlphaEvolve~\cite{alphaevolve}, OpenEvolve~\cite{openevolve}, ShinkaEvolve~\cite{shinkaevolve}, and ADRS~\cite{adrs} apply LLM agents to iteratively optimize algorithms and systems code, while GEAK~\cite{geak}, EvoEngineer~\cite{evoengineer}, AutoKernel~\cite{autokernel}, and KernelEvolve~\cite{kernelevolve} automate GPU kernel synthesis and tuning.
More recently, $\mu$Smith~\cite{usmith} and RSInfer~\cite{wu2026rsinfer} extend agentic optimization to full LLM serving engines, with RSInfer decoupling GPU-resident weights from mutable serving logic to support checked live updates and rollback.
However, prior RSI frameworks either execute serial loops, statically bind parallel workers to dedicated GPUs, or dispatch isolated kernels onto stateless accelerator pools, leaving multi-GPU serving RSI constrained by non-hardware decision bubbles, serial trunk convergence, and cold-restart churn.
\sys builds on hot-swappable engines such as RSInfer and introduces cluster-level disaggregation, speculative integration, and state-aware scheduling to achieve two-sided scaling across agents and GPUs.

\phm{Multi-agent coding coordination and concurrency control.}%
Recent studies show that scaling concurrent coding agents on a shared codebase requires dedicated system coordination beyond free-form peer messaging.
CooperBench~\cite{cooperbench} evaluates two-agent development on overlapping repositories and uncovers a ``curse of coordination,'' where peer-communicating agents suffer a 30\%--50\% drop in success rate relative to sequential execution due to miscoordination, broken commitments, and merge conflicts.
CAID~\cite{caid} coordinates asynchronous workers isolated in \texttt{git worktree}s through a centralized manager that dispatches dependency-aware subtasks and integrates branches via \texttt{git merge} and unit tests; while effective for deterministic functional decomposition, centralized per-task tracking and merging become serial bottlenecks when scaling to dozens or hundreds of exploratory optimization agents.
From a concurrency-control perspective, CoAgent~\cite{coagent} replaces blocking locking and abort-heavy optimistic control with an advisory MTPO protocol that fixes a global serialization order, notifies affected readers to repair conflicting plans, and rolls back misplaced writes via saga-style inverse tools.
Unlike transactional multi-agent updates where every edit must commit onto live shared state, serving RSI is a high-rejection search bound to physical GPU benchmarking: most candidates are discarded locally, and even conflict-free code merges require hardware-backed verification of monotonic end-to-end performance gains.
\sys addresses these requirements through decoupled trunk-level planning, snapshot-pinned local validation, and predecessor-gated speculative integration.

\phm{GPU cluster scheduling and pooled serving management.}%
Cluster schedulers such as Gandiva~\cite{gandiva} and AntMan~\cite{antman} improve GPU utilization by time-slicing, packing, and dynamically resizing long-running deep-learning jobs, while serving managers such as Llumnix~\cite{llumnix} dynamically reschedule live inference requests across replicas.
To curb model-switching latency on shared GPUs, PipeSwitch~\cite{pipeswitch} pipelines layer-wise weight transfers over PCIe with execution, and ServerlessLLM~\cite{serverlessllm} accelerates cold starts through multi-tier checkpoint storage and locality-aware loading.
These systems optimize either long-lived training allocations or repeated loading of immutable model binaries, whereas pooled serving RSI issues short, bursty leases that mix bare-GPU microbenchmarks with multi-GPU engine evaluations mutating source code, kernels, and topologies over the same model weights.
\sys bridges this gap by modeling physical GPU groups as stateful entities---bare devices or resident engines---and pairing affinity batching with lazy migration to maximize warm-weight reuse while cleanly isolating cold-restart boundaries.

    \section{Conclusion}
\label{sec:conclusion}

\sys is the first disaggregated RSI system to separate agent exploration from GPU execution, achieving two-sided scaling across both agent concurrency and GPU capacity.
It decouples trunk-level macro planning from snapshot-pinned local optimization to scale orthogonal exploration, speculatively validates queued candidates along gain-ranked, load-adaptive prefix chains for verified monotonic trunk evolution, and schedules mixed leases over stateful GPU groups with affinity batching to maximize warm resident-engine reuse.
Across production LLM serving workloads scaling up to 128 agents and 64 GPUs, \sys sustains up to 86\% GPU pool occupancy, scales verified evaluation throughput by up to 55$\times$, reaches target serving throughput 1.58$\times$ faster than statically bound multi-agent RSI, and outperforms stock SGLang by 35.9\% within one hour.

    \bibliographystyle{plain}
    \bibliography{main}

\end{document}